# Atomic scale visualization of edge photocurrent in topological crystalline insulator $Pb_{1-x}Sn_xSe$

*Seokjin Bae[1,2*], Arjun Raghavan[1,2], Miles Knudtson[1,2], Rajeshkumar Ulaganathan[3], Raman Sankar[4], Vidya Madhavan,[1,2*]*

[1] *Department of Physics, University of Illinois Urbana-Champaign, Urbana, IL 61801, USA.*

[2] *The Grainger College of Engineering, University of Illinois Urbana-Champaign, Urbana, IL 61801, USA*

[3] *Center for Nanotechnology, Indian Institute of Technology Roorkee, Roorkee 247667, India*

[4] *Institute of Physics, Academia Sinica, Nangang, Taipei 11529, Taiwan*

**The ability to measure light-matter interactions at ultrafast time scales has granted access to Floquet-Bloch states, the Higgs mode in superconductors, and potential light-induced superconductivity. However, very little is known about the effects of light on 1D-boundary modes of topological phases. In this work, we use ultrafast scanning tunneling microscopy (USTM) to study the response of edge modes in the topological crystalline insulator (TCI) $Pb_{1-x}Sn_xSe$ to near-infrared light. $Pb_{1-x}Sn_xSe$ undergoes a trivial to topological phase transition at $x_c$ ~ 0.18. Previous work has shown that odd step-edges in topological phase display topological 1D states at energies close to the Dirac point, which are absent in the trivial compounds. Local USTM measurements on step edges of the non-trivial x=0.3 compounds show an edge-enhanced transient current which decays within a picosecond. The edge-enhanced current is most prominent for biases near the Dirac point and is completely absent in the topologically trivial (x=0.1) compound, indicating that that it is related to the presence of the edge states. Based on the band structure, we propose bulk-to-boundary photo-excited carrier diffusion as a possible mechanism of enhancement. Our work demonstrates the capability to measure light-matter interaction in topological materials with spatial, temporal and energy resolution, and paves the way for visualizing light-induced topological phases such as Floquet-Chern insulator at the atomic-scale.**

[*]Correspondence to: sjbae@illinois.edu and vm1@illinois.edu

The concepts of Berry phases and band topology have become core ideas of modern condensed matter physics[1] and provided us a new lens to conceive and categorize exotic phases of quantum materials such as $Z_2$ topological insulator[2–5], Weyl semimetal[6], and Chern insulator[7]. In terms of experimental identification of non-trivial topology of a material, scanning tunneling microscopy (STM) has been one of the versatile tools with its capability of direct, atomic-scale visualization of a boundary modes arising from the bulk-boundary correspondence[8–12]. Beyond equilibrium, ultrafast light-matter interactions open a route to dynamically manipulate topology of matter via Floquet band engineering[13,14], as seen in the light-induced Floquet-Chern insulator phase in graphene[15,16] and magnetic Floquet-Weyl semimetal phase in $T_d$-$MoTe_2$[17,18]. However, the boundary modes induced by these light-induced topological phases have not been visualized. The primary reason is that these Floquet phases have very short lifetimes of less than a few picoseconds[16,18–20].

In this work, we develop and apply an ultrafast STM (USTM) with atomic spatial resolution and femtosecond timescale, to the study of the $Pb_{1-x}Sn_xSe$. Prior studies have shown that $Pb_{1-x}Sn_xSe$ goes through a trivial insulator to topological crystalline insulator (TCI) phase transition at $x_c \sim 0.18$[21], with the topological phase hosting 1D modes on step edges. USTM measurements on $x = 0.3$ samples in the TCI phase, reveal an enhanced transient current on step edges which decays within a picosecond. In contrast, measurements on $x=0.1$ samples which are topologically trivial, reveals a marked absence of such edge-enhancement, ruling out its geometric origin. Bias dependence studies further show that the edge-enhancement is maximized around the Dirac point (DP) where the edge mode resides, indicating that the edge-enhanced transient current and the topological edge modes are inherently connected.

$Pb_{1-x}Sn_xSe$ is a rock-salt crystal consisting of (Pb,Sn) and Se atoms (Fig. 1a). Its lattice parameter is ~ 0.61 nm[22]. The parent compound PbSe is a topologically trivial insulator[23,24] (Fig. 1b) with its Fermi energy ($E_F$) sits above conduction band minimum (CBM). Upon substitution of Pb by Sn, spin-orbit coupling changes and inverts valance (Se) and conduction (Pb,Sn) bands beyond crtical substitution ($x_c \sim 0.18$) at $\bar{X}$ and $\bar{Y}$ points[21,23–26]. Beyond $x_c$, the system enters to TCI phase where the mirror symmetry and corresponding mirror Chern number provide topological protection to the Dirac node along its mirror plane $\bar{\Gamma}\bar{X}$ and $\bar{\Gamma}\bar{Y}$[27,28]. This results in a band structure with two Dirac cones each near $\bar{X}$ and $\bar{Y}$ points (Fig. 1c)[24,29].

The dispersion of TCI phase (x=0.3, for example) along $\overline{\Gamma \mathrm{X}}$ and $\overline{XM}$ is illustrated in Fig. 1d. Note that the samples are n-type such that the DP and the bulk CBM is located below the $E_F$[9,21,30].

As the crystal structure is rock-salt, there can be two types of atomic step edges. One is an odd step where the step height corresponds to a half unit cell (measured to be ~0.35 nm, Fig. 1e, Supplementary Fig. 1c), and the other is an even step corresponding to a full unit cell (~0.7 nm, Supplementary Fig. 1d). The odd step has structural $\pi$-phase shift which switches Pb/Sn and Se orbital site across the edge (Fig. 1e), introducing mass inversion[31]. For TCI phase, this inversion gives rise to a localized 1D mode on the edge confined at the DP[31] (Jackiw-Rebbi soliton[32]). The resulting edge mode can be seen in the dI/dV conductance spectrum of a TCI sample (x=0.3) at the odd step (Fig. 1f) in comparison to that from the terrace (away from the edge). Note that the even step does not have this structural phase shift. As a result, its edge state is not confined at the DP but instead spread within the bulk gap as seen from a tight-binding calculations[9].

To examine ultrafast light-matter interactions on the edge mode of the TCI sample, we have developed USTM setup[33] inspired by previous literature[34–43]. Our USTM measurement consists of pairs of two identical near-infrared pump pulses with delay time $t_d$, at the wavelength of 1025 nm, pulse width of 240 fs, and repetition rate of 500 kHz (Fig. 2a) illuminating the tip-sample junction. Upon illumination, ultrafast real-time currents $i_1(t)$, $i_2(t,t_d)$ are generated and time-averaged by a pre-amplifier with 1 kHz bandwidth, resulting time-averaged current $I(t_d)$. When $t_d \gg \tau_r$ (relaxation time of the dynamics of the system), each pump pulse (pump #1,#2) independently generates identical amounts of $i(t)$ (Fig. 2b) and are registered to $I(t_d=\infty)$ as $\int 2i(t)dt$. In contrast, for $t_d < \tau_r$, the system has not fully relaxed when the pump #2 arrives and hence there comes extra contribution to the current dictated by the correlation between $i_1$ and $i_2$ (denoted as $i_{corr}(t,t_d)$). In this case, total ultrafast currents are registered to $I(t_d)$ as $\int [2i(t) + i_{corr}(t,t_d)]dt$. The amount of correlation current $\int i_{corr}(t,t_d)dt$ becomes larger as $t_d \rightarrow 0$, resulting in the delay time dependence of time-averaged current $I(t_d)$ (Fig. 2c). By extracting this $t_d$ dependent correlation component $\Delta I(t_d) = I(t_d) - I(\infty)$ by modulating $t_d$ with lock-in technique[33], one can extract relaxation of the system upon optical excitation with sub-picosecond timescale. Let us denote $\Delta I(t_d)$ as “transient current” for the rest of this work. More technical details on the extraction of $\Delta I(t_d)$ from pair-pulse correlation with lock-in technique and optical layout to manifest this scheme can be found in Supplementary information Sec. 3-4 and Supplementary Fig. 2-3.

With this USTM, our first task is to obtain a spatially resolved transient current map, $\Delta I(x,y,t_d)$, across the step edge. The topography of an 30 x 30 $nm^2$ area of a TCI sample S1 (x=0.3) with an odd step edge is shown in Fig. 2d. Figure 2e shows maps of $\Delta I(x,y)$ at representative time slices $t_d$ taken at this area. The step edges show a larger $\Delta I$ continuously distributed along the edge, with the overall signal level going down as time evolves. This enhancement at the step edges can clearly be seen in the horizontal distance plot of the $\Delta I$ (averaged along the vertical direction) at different $t_d$ in Fig. 2f.

To obtain information on the dynamics of this edge enhancement, we track detailed delay time evolution of $\Delta I(t_d)$. Shown in Fig. 2g is $\Delta I(t_d)$ measured along the rainbow line across the odd step, at $V_{bias}$ = - 75 mV, near the DP. The time evolution of $\Delta I$ exhibits a simple exponential decay with a clear enhancement at the step edge (cyan) compared to the terrace (red, blue) as discussed above. Interestingly, we find that the normalized time evolution $\Delta I(t_d)/\Delta I(0.4 \text{ ps})$ along the linecut shows good overlap between the edge and terrace (Fig. 2h). The identical decay time constants on the terrace and edge indicates that the relaxation back to equilibrium proceeds by the same mechanisms in both cases. Thus, the main difference between the edge and the surface is in the amount of generated transient current. This begs the question of what is responsible for the transient current and what role the edge states play in this enhancement.

A simple scenario is that the larger edge transient current is due to a geometric enhancement of the laser electric field at the step edge. To examine this possibility, we applied USTM to topologically trivial sample S2 (x=0.1) which shows no edge modes[9]. Fig. 3a,c show a $\Delta I(x,y)$ map for the TCI (S1, x=0.3) and trivial (S2, x=0.1) samples at an odd step at 0.4 ps. Unlike the TCI sample, the trivial sample shows no enhancement of the transient current at the edge. This can also be seen in the horizontal distance plot of the $\Delta I$ (averaged along the vertical direction) in Fig. 3b,d. While the TCI sample shows ~ 40% edge enhancement in $\Delta I$, the trivial sample shows a featureless spatial dependence. This comparison shows that the edge enhanced $\Delta I$ is not due to a geometric effect.

Having excluded a geometric origin for the phenomenon, we examine the realtionship between the existence of the edge state and the enhanced transient current by looking at the the bias dependence. Since the edge state primarily exists at the DP (Fig. 1f), the bias dependence of the enhancement will be illuminating. To do this we study the an odd step of another TCI sample S3 (x=0.3) with the DP at -80meV (Fig. 4a). The horizontal distance plot of the $\Delta I$ normalized by terrace level (terrace average) at different bias voltages at $t_d$ = 0.4 ps reveals that the edge enhancement is strongly bias dependent with a peak value at the DP (Fig. 4b). This is seen more clear in the plot of the maximum of edge $\Delta I$ normalized by terrace level at different biases (Fig. 4c). Note that the terrace level $\Delta I$ normalized by setpoints $I$ is small until the biases reach DP, and then starts to increase as the bias further decreases below DP (Fig. 4d), which will be discussed later.

Multiple pieces of evidence discussed above indicate that the edge enhancement in the transient current is most likely related to the presence of the edge state. An important clue to the origin of this enhancement is obtained from our optical pump-probe reflectance (OPPR) data obtained with the same setup on the same sample (Methods Sec. 6). Shown in Supplementary Fig. 5 is the overlay of the USTM transient current $\Delta I$, on the OPPR data $\Delta R$. The $\Delta I$ initially displays a sharp, fast decay (< 1 ps) and afterwards an absence of signal (below the noise level). This fast decay of $\Delta I$ is in excellent overlap with the fast component of the $\Delta R$ (Supplementary Fig. 5), which is attributed to hot carrier relaxation through electron-electron interactions. However, there is a notable absence of dynamics in $\Delta I$ after 1 ps where the OPPR component shows a slow decay up to ~ 10 ps. This slow decay has been attributed to relaxation from electron-phonon interactions or electron-hole recombination[44–46]. This comparison suggests that the $\Delta I$ in the TCI sample mostly originates from hot carrier relaxation and diffusion.

A possible physical picture that integrates all this information is the following. First, upon near-infrared optical excitation (1.2 eV) at $t_d$=0, high-energy photo-excited carriers (holes and electrons) are created (Fig. 5a). The high-energy holes occupies bulk valence band. Since the TCI samples are a n-type topological insulator (TI), when the high-energy holes relax into intermediate energy state through electron-electron interaction, those holes relax into the surface and edge states which resides in intermediate energies (Fig. 5b). This process results in bulk-to-surface and bulk-to-edge diffusion of the holes, yielding the light-induced change in tunneling current on the surface and the edge, which results in the $\Delta I$. In contrast, the high-energy electrons relax within bulk conduction bands and do not create such spatial diffusion, not cancelling out the $\Delta I$ from the hole diffusion. After 1 ps (Fig. 5c), the relaxation of the holes from intermediate to low energies includes multiple channels such as relaxation from the bulk valence band maximum (VBM) to surface state (SS), intraband relaxation in the surface state, interband relaxation from SS to bulk CBM, and direct transition from VBM to CBM. These process tends to last long (~10 ps) due to bottle-necked density of states (DOS) at the bulk VBM[44–46]. At these later timescales (2 ~ 10 ps), the diffusion from bulk VBM to SS and SS to bulk CBM likely cancel each other due to their opposite directions, yielding a marginal (if any) $\Delta I$ as seen in Fig. 2g.

This picture is consistent with the multiple observations. First, regarding the time evolution, considering that the relaxation of the energetic carrier from high to intermediate energy (process of Fig. 5b) is known to be ≈0.6 ps in a sister material $Bi_2Se_3$[44–46] (a 3D TI with Dirac surface state), the observed sub-ps decay time of $\Delta I$ in the TCI samples supports the scenario of transient current from high-energy hole diffusion. Second, regarding the edge enhancement, as the edge has extra DOS confined within the bulk gap centered at DP compared to terrace, these extra DOS could provide extra rooms for high-energy holes to diffuse into. This extra diffusion could be the origin of the edge enhancement of $\Delta I$ in the TCI samples which is maximized near the DP (Fig. 4c). Third, the edge enhancement does not depend on types of polarization and the direction of polarization with respect to the edge orientation (Supplementary Fig. 6-7), suggesting that the enhancement originates from a factor independent to the polarization, such as extra DOS on the edge. Lastly, regarding the bias dependence of the $\Delta I$ at the terrace, as the sub-ps relaxation of holes from high to intermediate energy is bottle-necked at the DP due to the low DOS around DP at the terrace, the sub-ps bulk to surface (terrace) hole diffusion would mainly occur at the energy below DP. In this case, one can expect that the $\Delta I$ starts to increases as the bias goes below DP, which is also observed in our samples (Fig. 4d).

In summary, in this work, we apply ultrafast STM to topological crystalline insulator $Pb_{1-x}Sn_xSe$ and observed light-induced transient current $\Delta I$ decaying at sub-ps timescale. The atomic scale mapping of this transient current directly visualizes the presence of edge enhancement in the TCI phase, and the its absence in the trivial phase, providing its relevance to the boundary modes of the TCI phase. The bias dependence study suggests that this enhancement is more prominent near DP where the edge mode resides. A model of photo-excited carrier diffusion is proposed to explain the observed phenomena. In together, our work provides foundation for the ongoing quest to directly visualize boundary modes of the light-induced topological phases at the ultrafast and atomic scale, such as an expected edge mode of Floquet-Chern insulator.

## Acknowledgements

This material is based on work supported by the US Department of Energy Office of Science National Quantum Information Science Research Centers as part of the Q-NEXT center, which supported the USTM work of S.B., A.R., and M.K. and provided partial support for USTM development. S.B. acknowledges support from the US National Science Foundation (NSF) Grant Number 2201516 under the Accelnet program of Office of International Science and Engineering (OISE). V.M. acknowledges support from the Gordon and Betty Moore Foundation’s EPiQS initiative through grant number GBMF9465 for the USTM instrument development. R.S. acknowledges the financial support provided by the Ministry of Science and Technology in Taiwan under Projects Nos. NSTC-114-2124-M001-004, NSTC-115-2923-M-001-006-MY3 and NSTC-114-2112M001-045-MY3 as well as support from the Academia Sinica for the budget of ASiMATE115-14. The authors are immensely grateful to Dongsung Choi, Masataka Mogi, and Fahad Mahmood for helpful discussions.

## Author Contributions:

S.B. and V.M., conceived the project. S.B. and A.R. constructed the USTM setup. S.B., A.R., and M.K. conducted USTM experiments under V.M’s supervision. R. U. and R.S. provided samples used in this study. S.B., A.R., M.K., and V.M. performed data analysis and wrote the manuscript with input from all the authors.

**Competing interests:** The authors declare that they have no competing interests.

**Data Availability:** Data for the main figures and Supplementary figures will be available at the Illinois Databank

# Figure 1

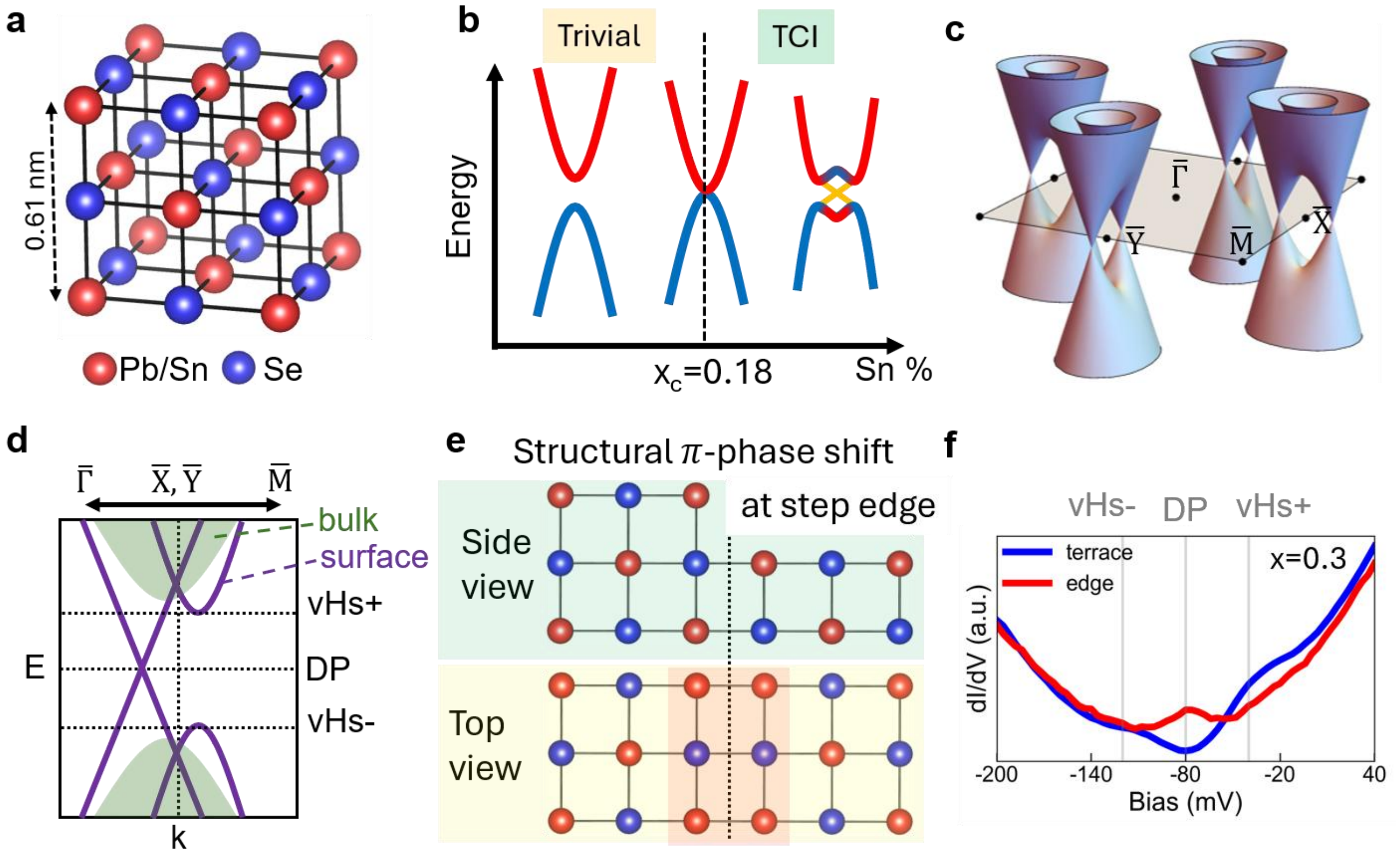

**Fig. 1 | Crystal and electronic structure of $Pb_{1-x}Sn_xSe$ and its atomic step edge.**

**a,** Crystal structure of $Pb_{1-x}Sn_xSe$ showing its rock-salt structure. **b,** Phase transition from trivial insulator to topological crystalline insulator (TCI) upon Sn substitution (x) with critical substitution $x_c$ ~ 0.18. **c**, Schematic band structure for TCI phase. **d**, Cross-section of the band structure of the TCI phase along $\bar{\Gamma}\overline{(X,Y)}$ and $\overline{(X,Y)M}$. Dirac point (DP) and van-Hove singularities (vHS) are denoted. **e**, A side view and top view of an odd atomic step edge, illustrating structural $\pi$-phase shift and switching of the (Pb,Sn) and Se atom positions across the step. **f**, Representative dI/dV conductance spectra (bias voltage $V_{bias}$ = -200 mV, DC setpoint $I$ = 100 pA) from an odd step edge and from terrace area (away from the edge) from a TCI sample (x=0.3). An edge mode can be clearly seen confined near DP.

## Figure 2

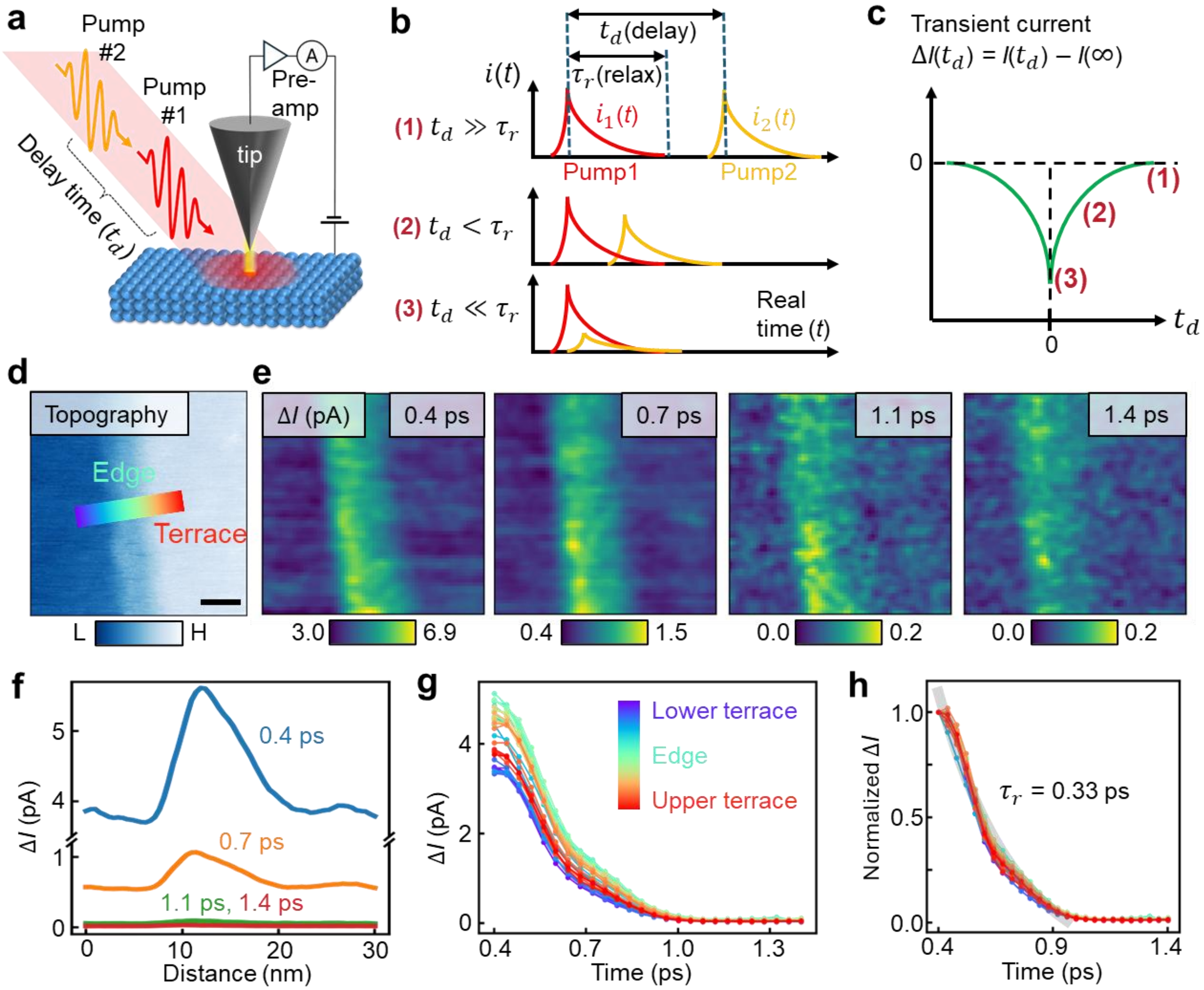

**Fig. 2 | Scheme of ultrafast STM transient current $\Delta I$ measurement, observation of edge-enhanced $\Delta I$ from the $\Delta I$ maps at representative time slices, and time evolution of the $\Delta I$ on the edge and terrace.**

**a**, Experimental geometry of the ultrafast STM (USTM). Tunneling current is being measured while a pair of two identical near-infrared pump pulses (pump#1,#2) with the delay time $t_d$ illuminate the junction. **b**, An example real-time ($t$) profile of ultrafast current generated by the pair of pumps ($i_1$, $i_2$) with respect to the relation between the delay time $t_d$ and the relaxation time $\tau_r$ of the dynamics of the system. (1) When $t_d \gg \tau_r$, two pumps independently generate an identical profile of $i(t)$ which decays with $\tau_r$. (2,3) When $t_d < \tau_r$, as the $2^{nd}$ pump arrives while the system is still partially excited, generating smaller amount of $i_2$. As $t_d \rightarrow 0$, this effect of pair-pulse correlation becomes larger. **c**, Resulting delay time dependence of the time-averaged current $I(t_d)$ registered to the STM circuit. By tracking contribution from the pair-pulse correlation with respect to delay time, one can obtain transient current $\Delta I(t_d) = I(t_d) - I(\infty)$, from which one can deduce the ultrafast dynamics of the system. **d**, A 30 x 30 $nm^2$ topographic image ($V_{bias}$ = -200 mV, $I$ = 30 pA) of an odd step edge ($\Delta z \approx 0.35$ nm) from a TCI sample S1 (x=0.3). The rainbow line denotes positions where each $\Delta I(t_d)$ in (g) is taken. The scale bar is 5 nm. **e**, $\Delta I$(x,y) maps taken at the same area in (d) at the representative time slices ($V_{bias}$ = -75 mV, $I$ = 200 pA, fluence (FL) = 0.17 $mJ/cm^2$). **f**, A horizontal distance plot of the $\Delta I$ (averaged along the vertical direction) from the $\Delta I$ maps in (e). **g**, Time evolution of $\Delta I(t_d)$ ($V_{bias}$ = -75 mV, $I$ = 200 pA, FL = 0.17 $mJ/cm^2$) at the positions denoted in (d), showing enhanced transient current on the edge. **h**, $\Delta I(t_d)$ normalized by $\Delta I$(0.4 ps) at each position, showing the same decay time constant of $\approx$ 0.33 ps between the edge and terrace, which suggests $\Delta I$ from them follows the same mechanism.

# Figure 3

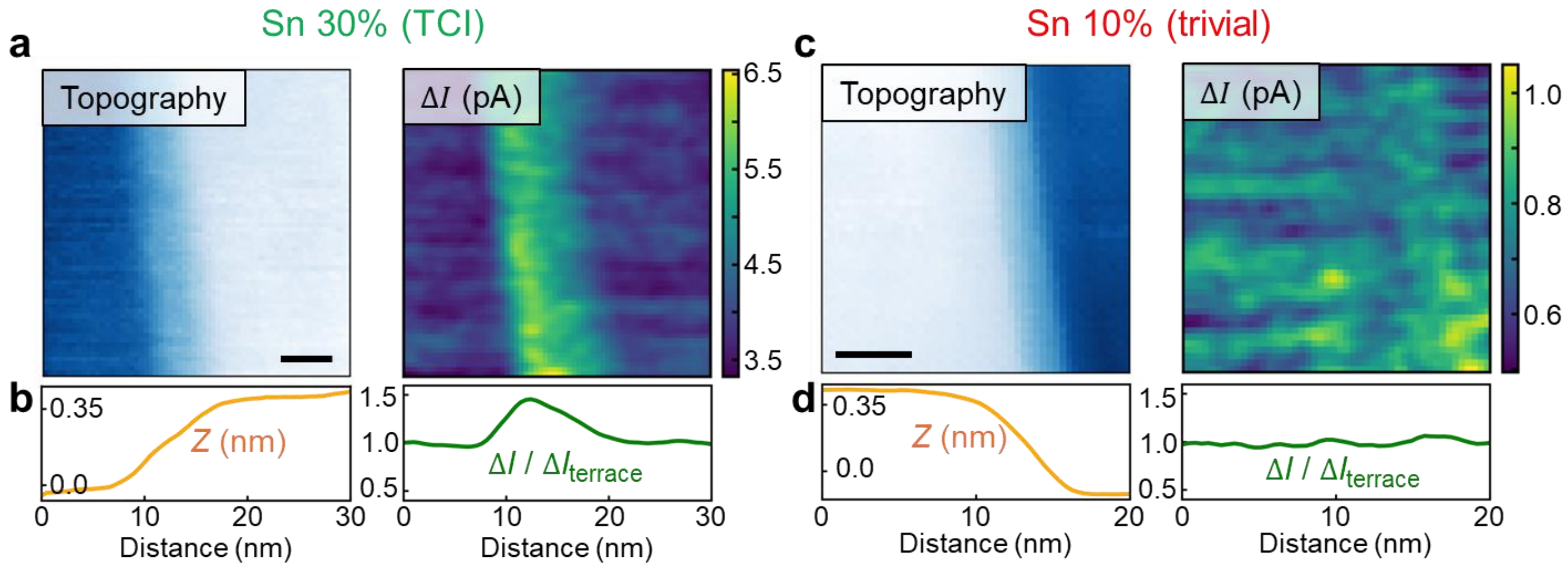

**Fig. 3 | Comparison of the edge enhancement in $\Delta I$ between TCI and trivial samples.**
**a,** A 30 x 30 $nm^2$ topographic image (left) and $\Delta I$ map (right) from the TCI sample S1 (x=0.3) at $V_{bias}$ = -75 mV (near DP), $I$ = 200 pA, $t_d$ = 0.4 ps, FL = 0.17 $mJ/cm^2$ (from Fig. 2d,e). The scale bar is 5 nm. **b**, A Topographic height $Z$ (orange) and horizontal distance plot of $\Delta I$ (green) normalized by the terrace level $\Delta I_{terrace}$ ($\Delta I$ outside the edge) show a clear edge enhancement of the transient current at the odd step of the TCI sample. **c,** A 20 x 20 $nm^2$ topographic image (left) and $\Delta I$ map (right) from the trivial sample S2 (x=0.1) at $V_{bias}$ = -110 mV (mid-gap), $I$ = 200 pA, $t_d$ = 0.4 ps, FL = 0.17 $mJ/cm^2$. The scale bar is 5 nm. **d**, A Topographic height $Z$ (orange) and horizontal distance plot of $\Delta I/\Delta I_{terrace}$ (green) show an absence of the edge-enhancement at the odd step of the trivial sample.

# Figure 4

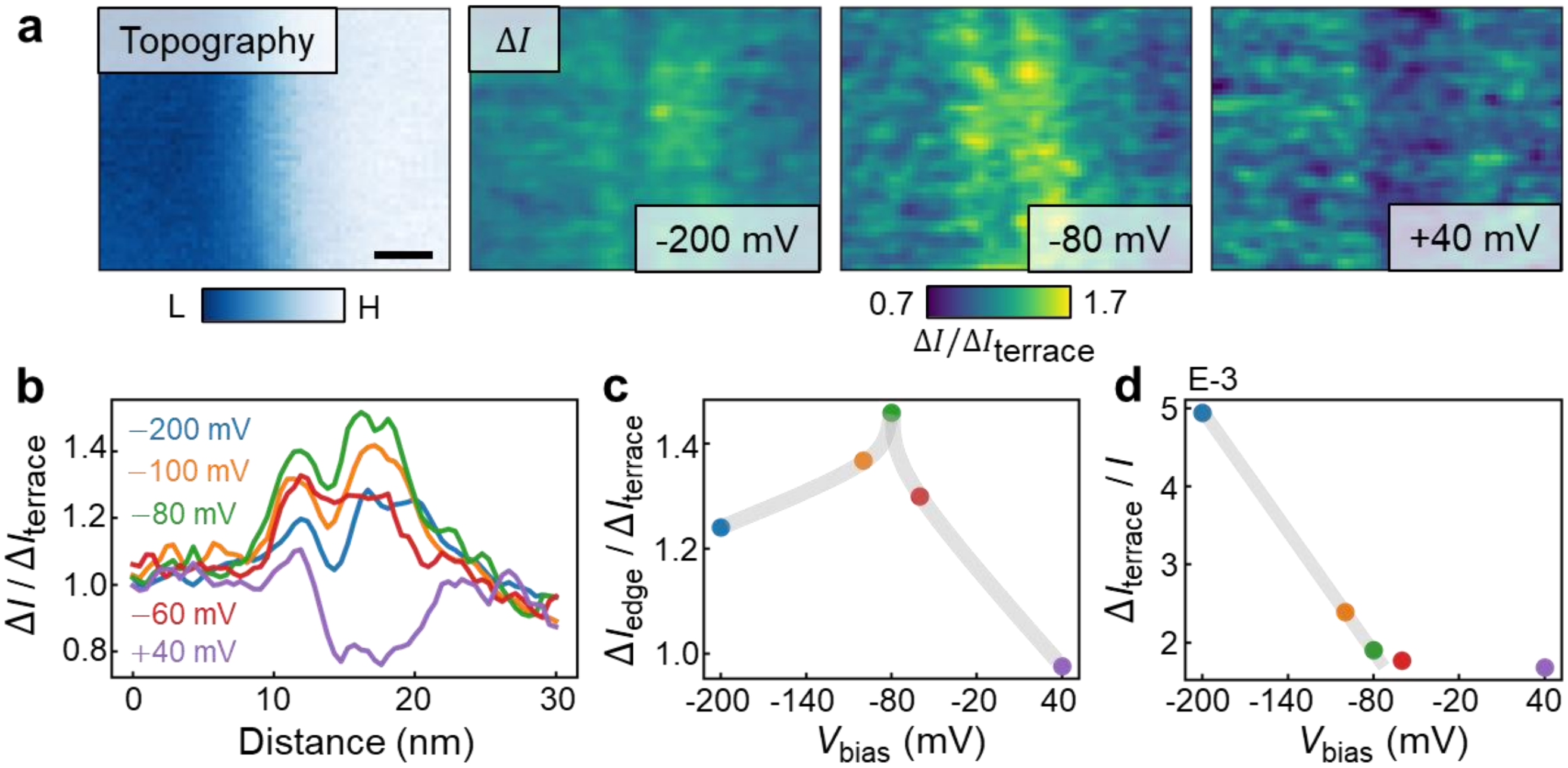

**Fig. 4 | Bias dependence of the edge enhancement of $\Delta I$ in the TCI phase.**

**a,** A 30 x 25 $nm^2$ topographic image ($V_{\text{bias}}$ = -80 mV, $I$ = 149 pA) of an odd step from another TCI sample S3 (x=0.3) and the terrace-normalized $\Delta I$ maps at this area at the representative biases ($V_{\text{bias}}$ = -200 mV, $I$ = 300 pA, $V_{\text{bias}}$ = -80 mV, $I$ = 149 pA, and $V_{\text{bias}}$ = +40 mV, $I$ = 145 pA) at $t_{\text{d}}$ = 0.4 ps, FL = 0.15 $mJ/cm^2$. Here, the setpoint at different biases are chosen from the I-V curve to ensure the tip height $z$ remains constant between the different biases. The scale bar is 5 nm. The full dataset including other biases can be found at Supplementary Fig. 8. **b**, A horizontal distance plot of the $\Delta I/\Delta I_{\text{terrace}}$ for various biases. DP shows the largest edge enhancement of $\Delta I$. **c**, The maximum of $\Delta I$ on the edge ($\Delta I_{\text{edge}}$) divided by the terrace level ($\Delta I_{\text{terrace}}$), again showing a maximum near DP. **d**, The $\Delta I_{\text{terrace}}$ normalized by setpoint $I$ along various biases. It starts to increase below the bias near DP.

**Figure 5**

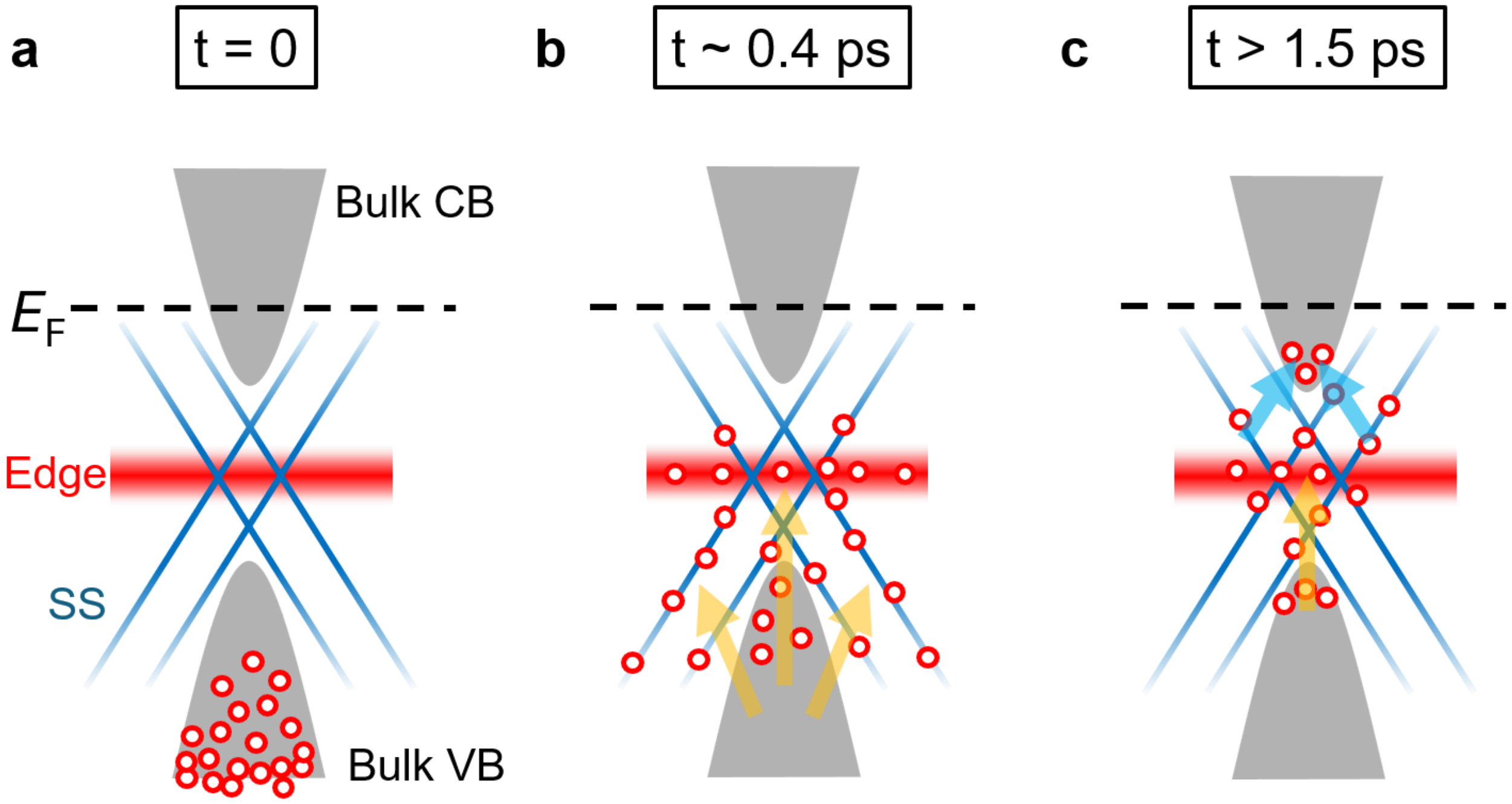

**Fig. 5 | Bulk-to-surface/edge photoexcited hole diffusion as the origin of decay timescale of $\Delta I$ and the edge enhancement in the TCI phase.**

**a**, Photoexcitation of the high-energy holes when a pump arrives ($t=0$) for the TCI phase. The red circle denotes photoexcited holes. The grey shades are bulk conduction band (CB) and valence band (VB). The dotted line is Fermi energy ($E_F$). The blue lines are the Dirac surface states (SS). The red shade is the edge mode at the odd step. Upon photoexcitation with the 1.2 eV photons, the excited high-energy holes mainly occupy the bulk VB. **b**, Within sub-ps timescale after the pump, these high-energy holes relax into intermediate energies through electron-electron scattering. As the surface and edge states take major portion at the intermediate energy, bulk to surface/edge hole diffusion occurs during the relaxation, giving rise to transient current $\Delta I$ on these boundaries. More states at the edge make more room for the holes to diffuse into, increasing $\Delta I$ on the edge. **c**, After a picosecond, the holes at intermediate energies further relax into low energies. Diffusion from VBM to SS and SS to CBM relaxation mostly cancels out each other, and SS intra-band scattering does not produce net increase in hole concentration on the surface. Thus, these later processes do not contribute noticeable $\Delta I$.

# Supplementary information for

## Atomic scale visualization of edge photocurrent in topological crystalline insulator $Pb_{1-x}Sn_xSe$

## Table of Contents

### Methods Sections

### Supplementary Figures

# Methods

## 1. Single crystal growth of $Pb_{1-x}Sn_xSe$

High quality single crystals of $Pb_{1-x}Sn_xSe$(x=0.1-0.5) were obtained using Self-Selecting Vapor Growth method (SSVG)[1,2]. The SSVG involved two stages in order to control the severe Se vapor loss and maintain the expected Pb:Sn ratio. In the first stage, we grew bulk $Pb_{1-x}Sn_xSe$ crystals by the conventional melt growth approach. Stoichiometric amounts of the mixture of Pb,Sn and Se powders with purity of 99.999% was loaded into a quartz-glass ampoule in an argon-filled glove box. The ampoule was sealed after being evacuated to about $3×10^{-4}$ Torr. The sealed ampoule was slowly heated to $850^{\circ}C$ and held for 24 hours. The furnace was slowly cooled down to $600^{\circ}C$ at a cooling rate of $5^{\circ}C$ $min^{-1}$ , followed by furnace cooling to room temperature. The obtained $Pb_{1-x}Sn_xSe$ crystals were subsequently ground into powders as the source material for the following SSVG growth. In the second stage, each $Pb_{1-x}Sn_xSe$ pre-reacted powder sample (~10 grams) was carefully placed in the quartz tube and sealed under vacuum. The sealed ampoule was placed inside a three zone horizontal furnace with a large temperature gradient ($2^{\circ}C/cm$) within 30 cm. The SSVG process was carried out by keeping the hot zone at $830^{\circ}C$, middle zone at $775^{\circ}C$, and the cold zone at $725^{\circ}C$ for 4~5 days. The crystals were grown in the middle zone.

## 2. Scanning tunneling microscopy/spectroscopy

The $Pb_{1-x}Sn_xSe$ samples used in the experiments were cleaved in situ at room temperature and immediately transferred to an STM chamber of USM1200LL STM (Unisoku). All STM experiments were performed in an ultrahigh vacuum (better than $1 × 10^{-10}$ Torr) and at temperature of 77 K. All the parameters (setpoint voltage and current) of the STM topographic images and dI/dV conductance spectra are listed in the captions of the figures. Unless otherwise noted, the differential conductance (dI/dV) spectra were acquired by a standard lock-in amplifier at a modulation frequency of 913.1 Hz. The STM tip made from tungsten was fabricated by electrochemical etching.

## 3. Optical layout and laser parameters for the ultrafast scanning tunneling microscopy (USTM)

The optics layout and the detailed measurement scheme for USTM is the same as described in Supplementary information of Ref.[3] except that the tip is in tunneling in this work rather than point-contact. For the reader’s convenience, the description is repeated here.

As shown in the optics layout of the USTM setup (Supplementary Fig. 2), the ultrafast optical pulse train of 1025 nm wavelength (1.21 eV), 240 fs pulse width, and 1 MHz repetition rate is generated by a Yb:KGW regenerative amplifier laser system (PHAROS PH2-10W, Light Conversion). The generated pulse train is split into two by 50:50 beam splitter (pump #1 and pump #2). For a lock-in measurement of pair-pulse correlation to extract the transient tunneling current $\Delta I$ (See the next section of Methods), each pulse train passes through an individual acousto-optic modulator (AOM) which picks every even or odd pulses in the train, so that the repetition rate of the output becomes 500 kHz. The pulse picking timing is controlled by the waveforms sent from an arbitrary function generator (AFG) (ARB Rider 2182, Active Technologies). A lock-in amplifier sends TTL trigger whose high/low voltage state switches the triggered AFG and AOM between even- to odd-pulse-picking mode, giving a digital modulation on the delay time $t_{\mathrm{d}}$. Then pump #2 goes through mechanical delay stage to give a set delay time ($t_{\mathrm{d}}$). The two pulse trains are merged by beam splitter and become colinear. Before getting into the STM chamber, the polarizations of the pump #1, #2 are rotated together by a half-wave plate to align them to the specific crystallographic direction of interest. Then, both pumps pass through $CaF_2$ view port and are focused on the tip-sample junction by a ZnSe aspheric lens (Avantier Inc.) on a lens piezo stage of USM1200LL STM (Unisoku). The incident angle of the beam to the surface normal direction of the sample is 55 degrees. The beam is focused to an elliptic spot (due to the incidence angle) with a size estimated to be 10 $\mu$m x 17 $\mu$m ($1/e^2$ diameter). To ensure the alignment of the beam spot to the tip-sample junction, the reflected beams go to a CMOS camera. The real-time current $i(t)$ from the tunnel junction during illumination is amplified by a pre-amplifier (Femto DLPCA-200), time-averaged due to the low bandwidth (1 kHz) of the pre-amplifier, and goes to STM controller to run the feedback loop. The transient component of the current $\Delta I(t_d)$, which is modulated at lock-in TTL frequency, is demodulated at the lock-in amplifier.

## 4. Lock-in measurement of the pair-pulse correlation for extracting transient USTM current $\Delta I$

The concept of lock-in measurement of the pair-pulse correlation for extracting transient current is introduced in Ref[3–6], but it is explained here again for the reader’s convenience. As shown in Fig. 2b of the main text, correlation of the ultrafast currents $i_1(t)$, $i_2(t)$ generated by two pump pulses (pair-pulse correlation) could introduce delay time $t_d$ dependent time($t$)-averaged total current $I(t_d)$. Because the transient component ($t_d$ dependent) due to the pair-pulse correlation is typically much smaller compared to the DC component, the transient component needs to be separated from DC component and noises at other frequencies to make a sensitive measurement on it with a detectable signal-to-noise ratio. To separately extract the transient component due to pair-pulse correlation ($\Delta I$) from the $I$, a lock-in amplifier digitally modulates the delay time between two pump pulses in following manner.

As illustrated in Supplementary Fig. 3, the pulse trains of pump#1,#2 at 1 MHz pass through AOM #1, #2 which act as pulse picker #1, #2. The pump #2 pass through the delay stage which imposes a short set delay time $t_d$ < 1 ns. Then, both pumps are merged by a beam splitter and illuminates the sample. In terms of pulse picking, the pulse picker #2 always picks even pulses and blocks odd pulses regardless of lock-in TTL trigger state. On the other hand, the pulse picker #1 picks even pulses when the lock-in TTL volage is high, and picks odd pulses when the TTL voltage is low. As a result, when the TTL voltage is high, the delay time between pump #1,#2 becomes the set delay time $t_d$ set by the delay stage. If $t_d$ is smaller than the relaxation time of the dynamics of the system $\tau_r$ upon optical excitation, the $t_d$ dependent pair-pulse correlation, which tells us about the dynamics of the system, will be included in the time-averaged current $I(t_d)$. Now, when the TTL voltage is low, the delay time between pump #1, #2 becomes $t_d$ + one pulse interval (1 / 1 MHz = 1 $\mu$s). As 1 $\mu$s is typically much longer than the relaxation time $\tau_r$ of photoexcited dynamics in most systems, the pair-pulse correlation contribution in the $I(t_d)$ is gone.

Once the lock-in starts to modulate TTL voltage between high and low state, the delay time between pump #1, #2 digitally modulates between $t_d$ and $t_d + \infty$ (1 $\mu$s), resulting in a modulation of time-averaged current $\Delta I(t_d) = I(t_d) - I(\infty)$. This modulation $\Delta I(t_d)$ only extracts the $t_d$ dependent transient component of the current due to pair-pulse correlation, providing sub-picosecond timescale in USTM measurement. Note that the modulation frequency (477 Hz) is lower than the preamplifier bandwidth (1kHz) so that the extracted transient USTM current $\Delta I(t_d)$ can be measured even after the preamplification. Also note that the pairs of pulses come at 500 kHz, repeating them ~ 500 times during each high and low state of the lock-in TTL voltage. This accumulates the small signal from the individual pair-pulse correlation into measureable level.

## 5. Fluence and polarization dependence of the USTM transient current $\Delta I$

The fluence (FL) of the pump pulses used in Fig. 2-4 in the main text ranges 0.15 ~ 0.17 mJ/cm2. The detailed FL dependence study is displayed in Supplementary Fig. 4. In terms of the effect of laser beam polarization, the types of polarization (S-pol, P-pol, circular) only affects overall scaling factor of $\Delta I$ and the ratio of the edge enhancement is the same (Supplementary Fig. 6). There is no circular dichroism in $\Delta I$. The direction of polarization with respect to the edge does not qualitatively affect $\Delta I(t_d)$ as seen in Supplementary Fig. 7.

## 6. Optical pump-probe reflectance (OPPR) measurement

The optical layout of the OPPR measurement in this work is the same as described in Supplementary information (Method Sec 5) of Ref.[3]. The FL of the pump and the probe is 0.42 $mJ/cm^2$. The pump is S-polarized and the probe is P-polarized

# Supplementary References

# Supplementary Fig. 1

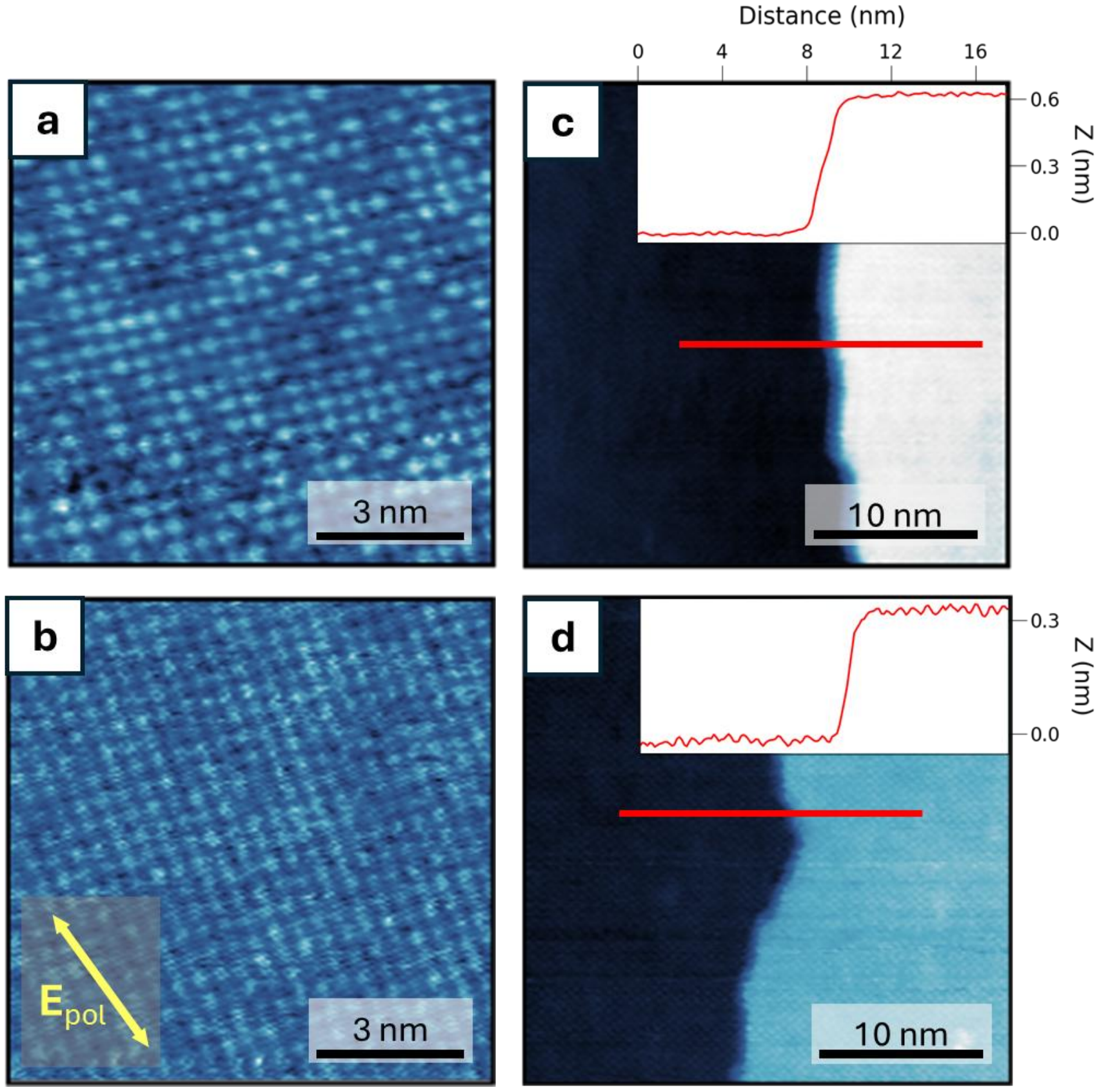

**Supplementary Fig. 1 | Atomic scale topographic image and odd/even step edges of $Pb_{0.7}Sn_{0.3}Se$ (x=0.3) at 77K.**

**a**, Topographic image taken at bias voltage $V_{bias}$ = -80 mV and setpoint current $I$ = 120 pA with atomic resolution. **b**, Topographic image taken at $V_{bias}$ = -120 mV, $I$ = 19 pA under illumination with fluence (FL) of each pump at 0.15 $mJ/cm^2$ and polarization $\mathbf{E}_{pol}$ as denoted with the yellow arrow. Atomic resolution is still visible. **c**,**d**, Representative topographic images of even ($\Delta z \approx 0.61$ nm) and odd ($\Delta z \approx 0.35$ nm) step edges identified with Z-height linecut; red lines indicate linecut positions in the topographic images.

# Supplementary Fig. 2

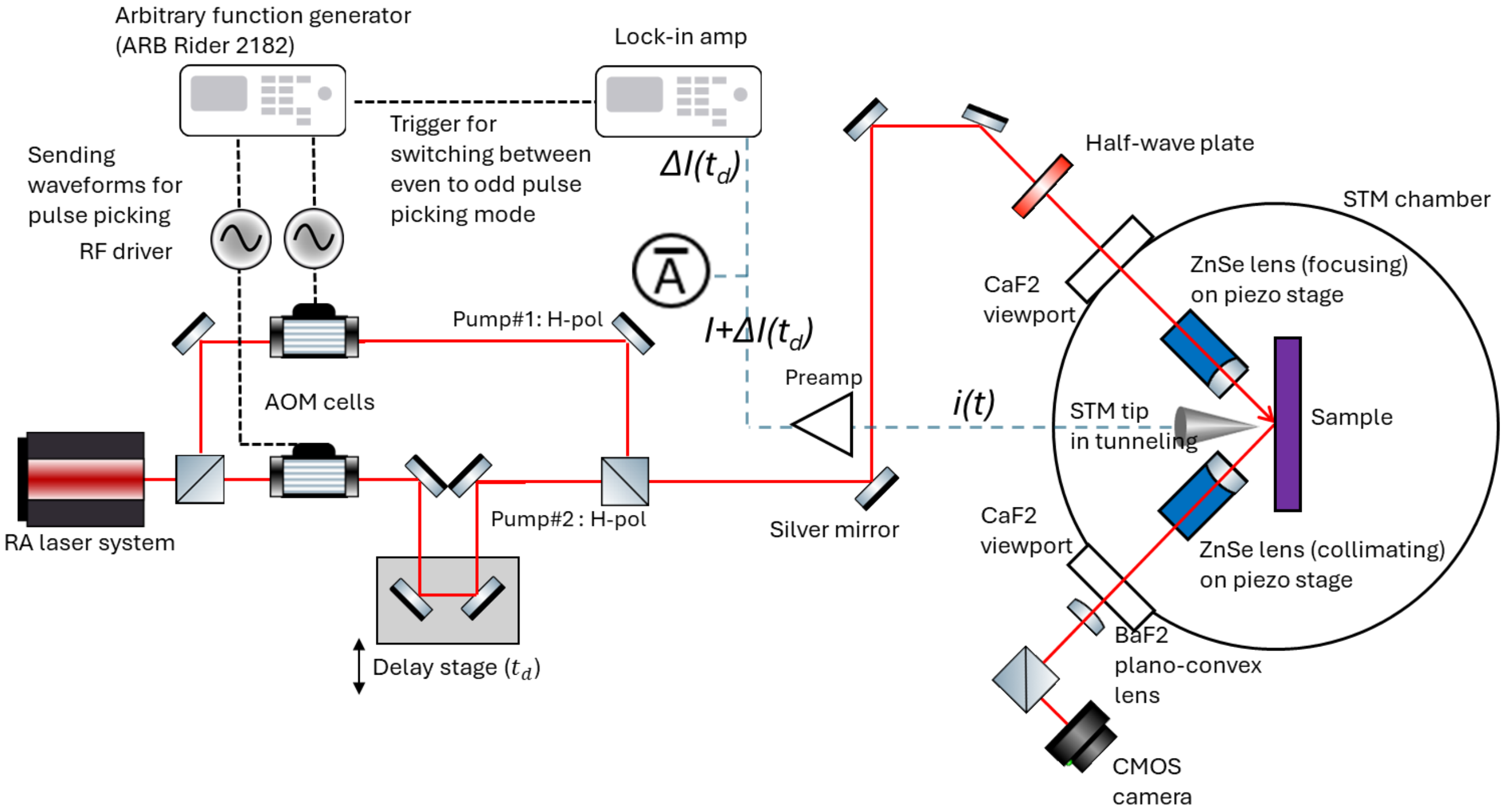

**Supplementary Fig. 2 | Optics layout for ultrafast scanning tunneling microscopy (USTM) current measurement with pair-pulse correlation scheme.**

Detailed explanation of each component can be found in Methods Sec. 3-4.

# Supplementary Fig. 3

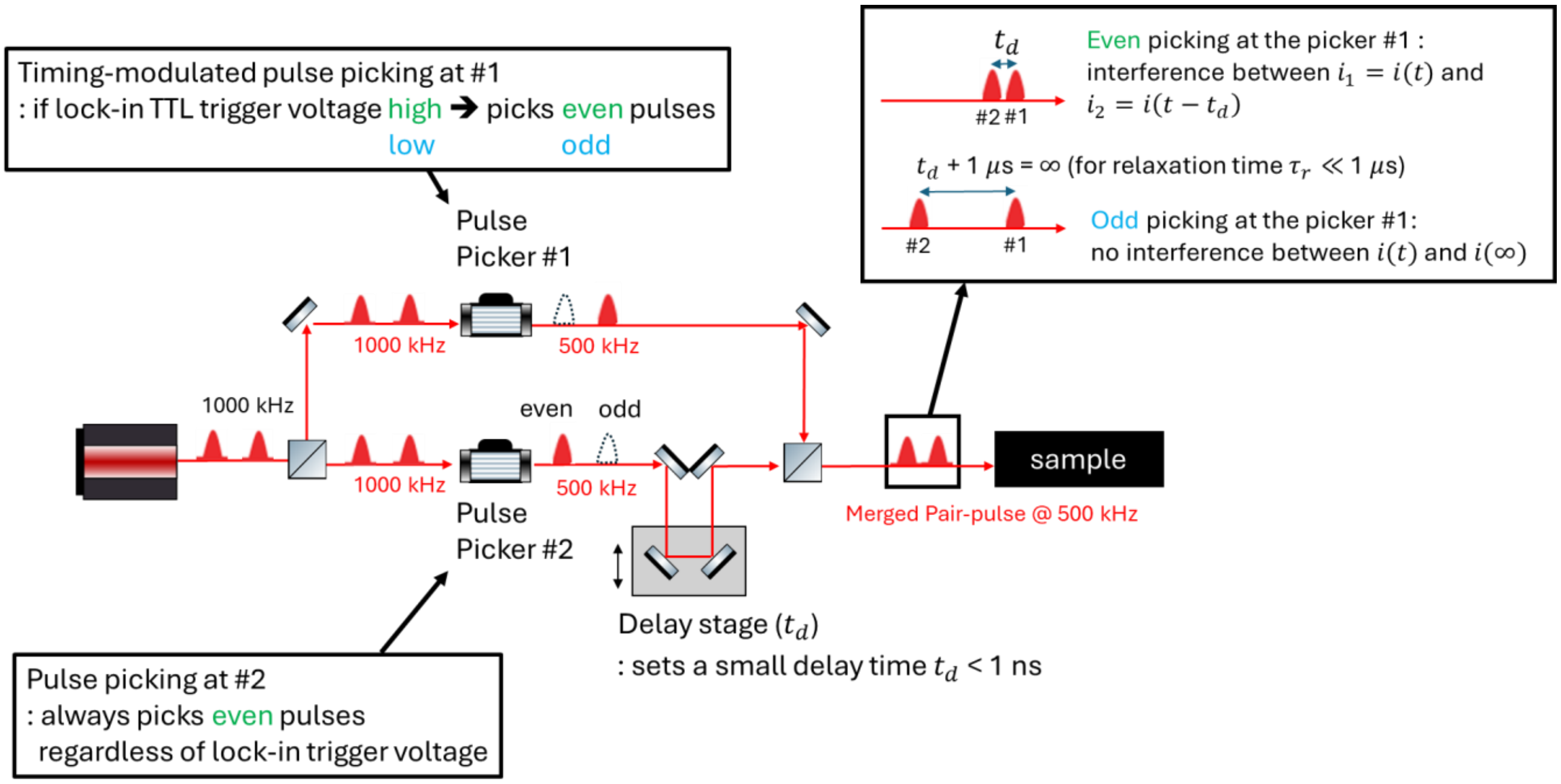

**Supplementary Fig. 3 | Digital delay time modulation for lock-in measurement of pair-pulse correlation.**

Detailed explanation of scheme can be found in Methods Sec. 4.

# Supplementary Fig. 4

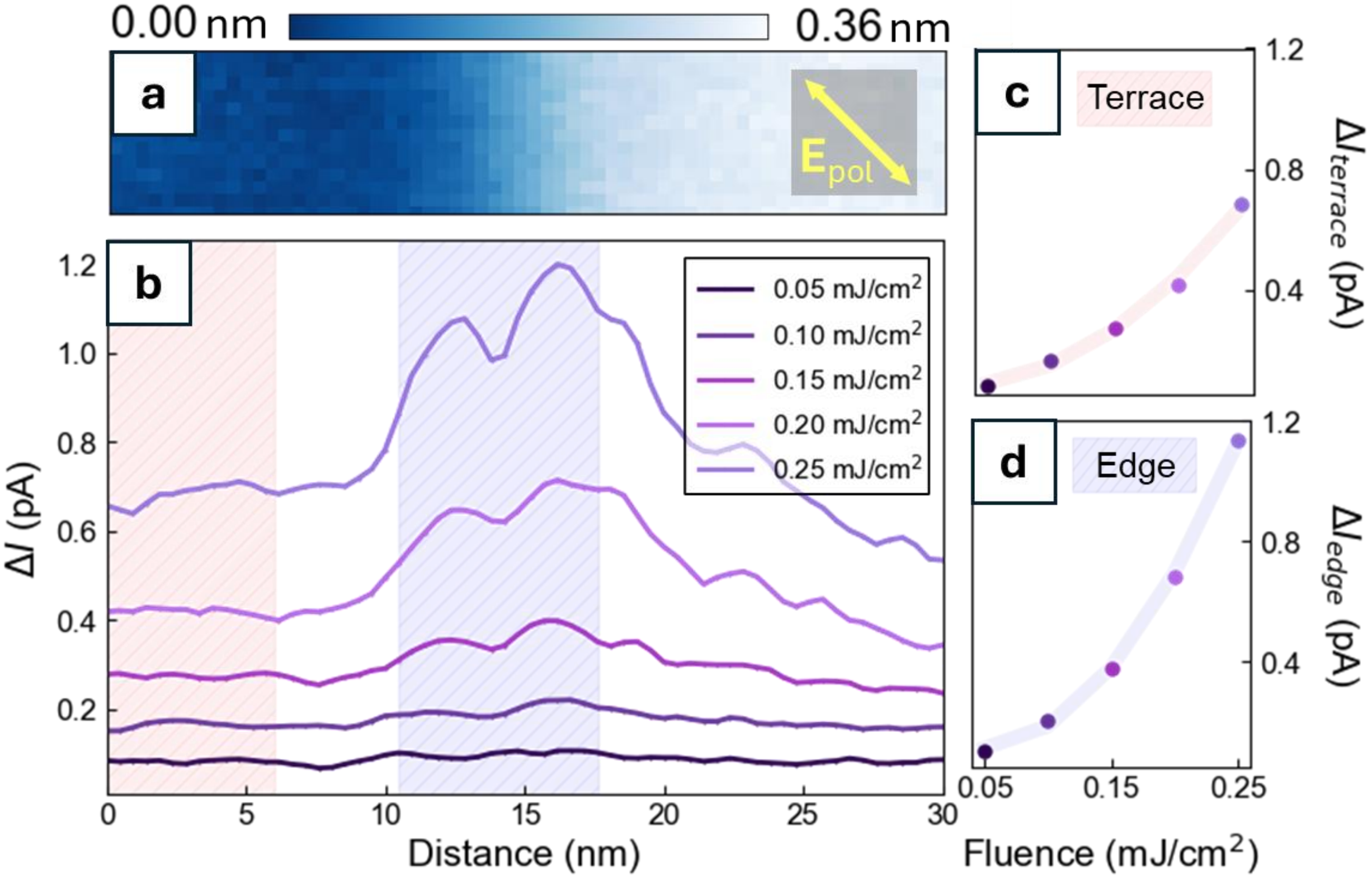

**Supplementary Fig. 4 | Fluence dependence of the USTM transient current $\Delta I$.**

**a**, A 30 x 25 nm$^2$ topographic image of an odd step from the TCI sample S3 ($V_{\text{bias}}$ = -80 mV, $I$ = 150 pA). **b**, Horizontal distance plot (vertically averaged) of transient current $\Delta I$ maps ($V_{\text{bias}}$ = -80 mV, $I$ = 150 pA, $t_{\text{d}}$ = 0.4 ps) at different fluences (FL). Hatched orange and blue regions indicate the areas to extract the average of $\Delta I$ from the terrace and the areas to extract the average of two maxima $\Delta I$ from the edge at each FL, which are plotted in (c) and (d), respectively. **c-d**, FL dependence for the averaged $\Delta I$ at the terrace ($\Delta I_{\text{terrace}}$) and the maximum of $\Delta I$ at the edge ($\Delta I_{\text{edge}}$) with quadratic fits with respect to the fluence, implying $\Delta I \sim \text{FL}^2$ from both the terrace and edge. Note that as the amount of photocurrent is proportional to the number of photo-excited carriers, the fluence dependence of the photocurrent from single pump beam is expected to be linear[7,8] ($J_{\text{photo}} \sim \text{FL}^1$). This may suggest that the leading order of the $\Delta I$ is the correlation term $\sim i_1 i_2$ and so that $\Delta I \sim \text{FL}^2$.

# Supplementary Fig. 5

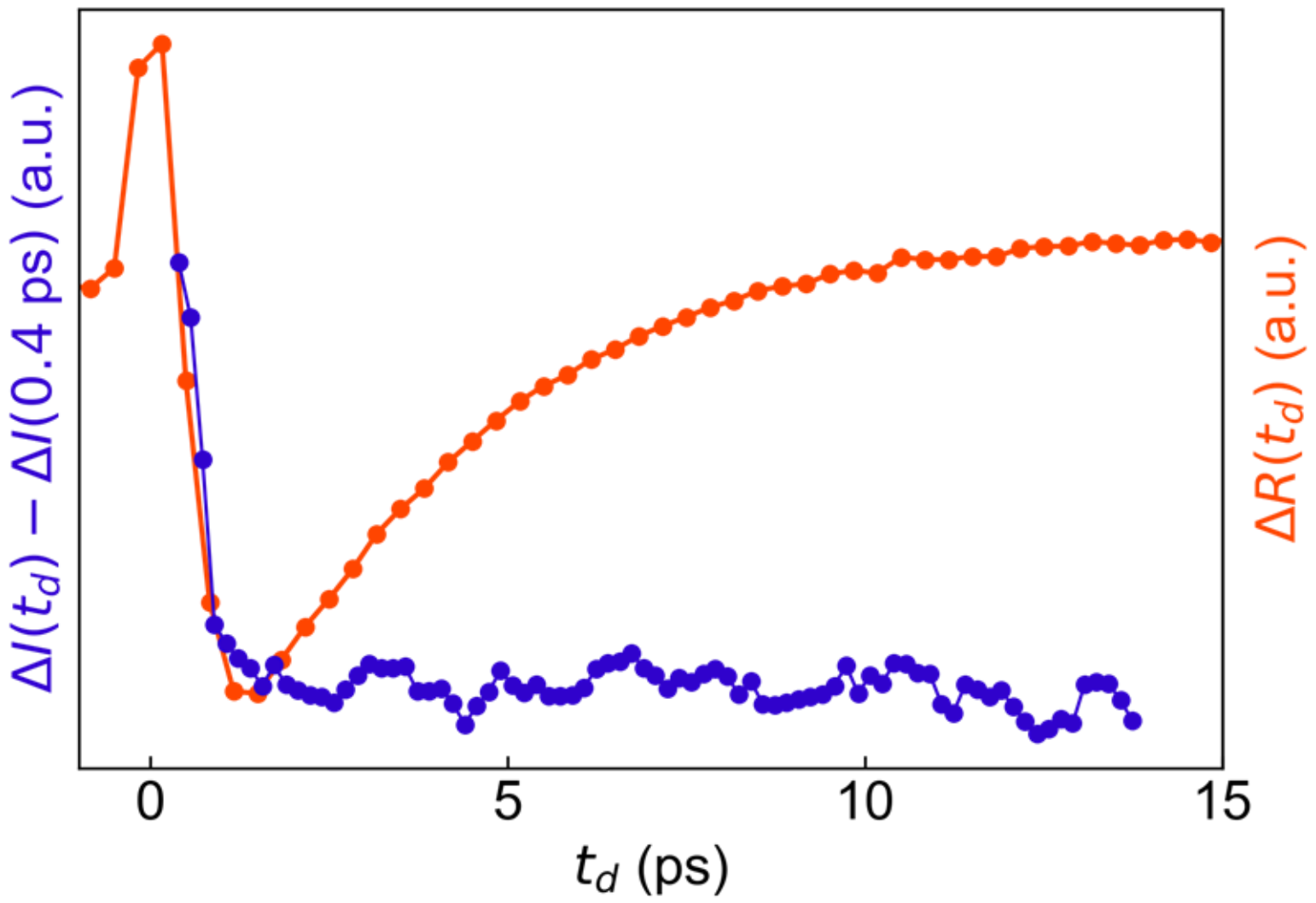

**Supplementary Fig. 5 | Comparison of the time evolution between USTM transient current $\Delta I$ and optical pump-probe reflectance (OPPR) $\Delta R$ from the TCI sample (x=0.3).**

Obtained on the TCI sample S1, the USTM $\Delta I(t_d)$ (orange) is offset by the initial value ($\Delta I$(0.4 ps)) and overlayed with the OPPR $\Delta R$ (blue) for a comparison. The $\Delta I$ was taken with $V_{bias}$ = -80 mV, $I$ = 200 pA, FL = 0.16 $mJ/cm^2$, and $\mathbf{E}_{pol}$ = S-polarized. The $\Delta R$ was taken with $FL_{pump}$ = $FL_{probe}$ = 0.42 $mJ/cm^2$, $\mathbf{E}_{pump}$ = S-pol, and $\mathbf{E}_{probe}$ = P-pol. Until $t_d \approx 1$ ps, both $\Delta I$ and $\Delta R$ display a similar “fast” time evolution, implying that their fast evolution originates from the same type of dynamics. After roughly 1 ps, the $\Delta R$ shows “slow” response distinct to the fast response, implying a different type of dynamics kicks in to the system and is probed by OPPR. In contrast, the $\Delta I$ shows a signal below the noise floor, implying it is insensitive to the slow type of dynamics.

# Supplementary Fig. 6

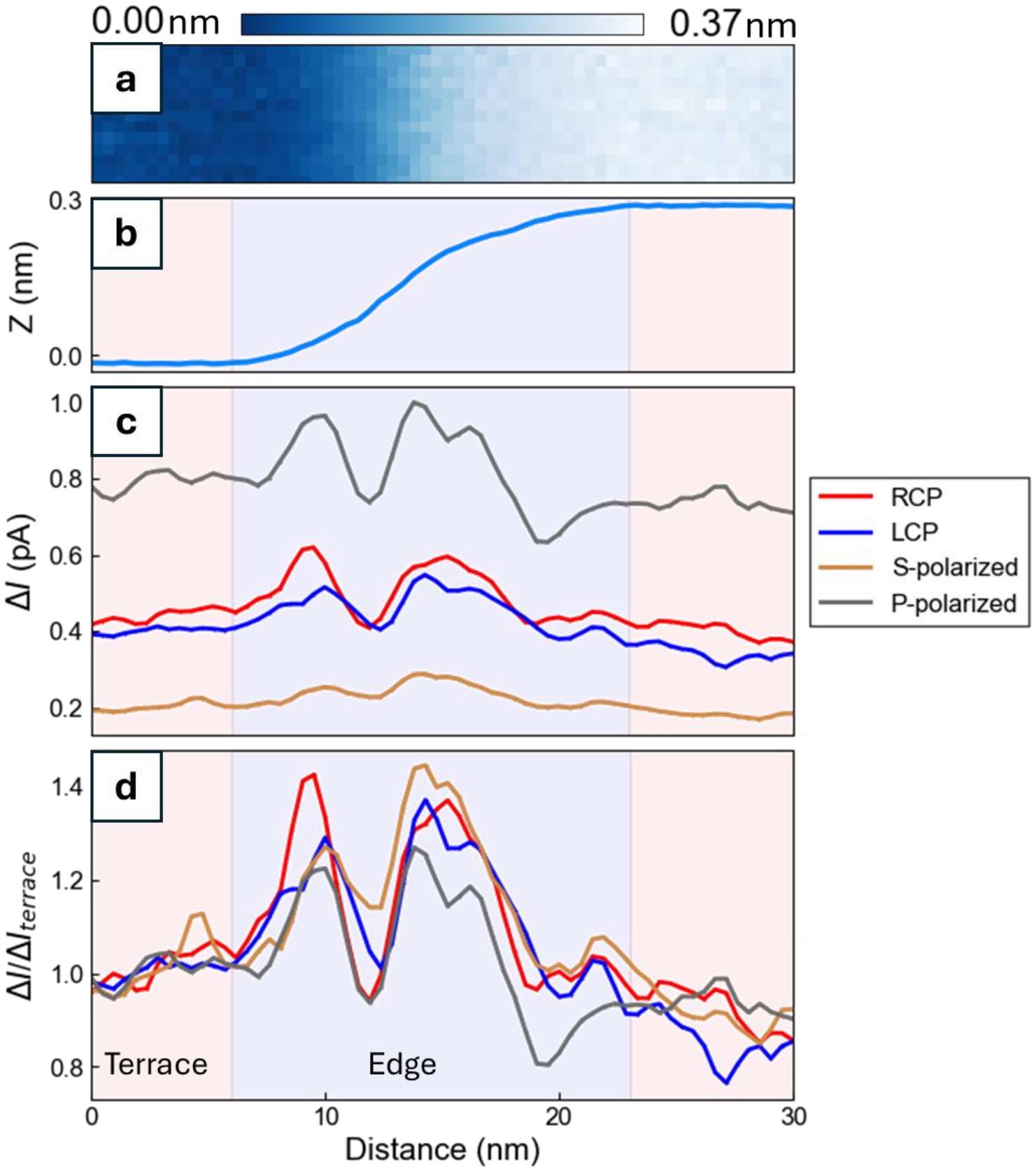

**Supplementary Fig. 6 | Comparison of the edge enhancement in $\Delta I$ from different types of laser polarization.**

**a**, A topographic image (30 nm x 12.5 nm, $V_{\text{bias}}$= -80 mV, $I$ = 100 pA, $t_d$ = 0.4 ps, FL = 0.15 $mJ/cm^2$, TCI sample S3: x=0.3) where the $\Delta I$ maps for various types of beam polarization were taken. **b,** Linecut of the topographic image in (a) showing characteristic ~0.3 nm height of the odd step edge. **c**, Horizontal distance plots (vertically averaged) of the $\Delta I$ maps for the different polarization types; S-polarized (S-pol, brown), P-polarized (P-pol, grey), right-handed circularly polarized (RCP, red), and left-handed circularly polarized (LCP, blue). The blue and orange shaded areas indicate the edge and terrace regions, respectively. The $\Delta I$ does not display circular dichroism. Instead, the overall level of the $\Delta I$ scales up as the out-of-plane component (P-component) of the beam increases (P-pol > circular > S-pol). **d**, The $\Delta I$ maps in (c) normalized by the terrace level $\Delta I_{\text{terrace}}$, showing that the edge enhancement is independent to the types of polarization.

# Supplementary Fig. 7

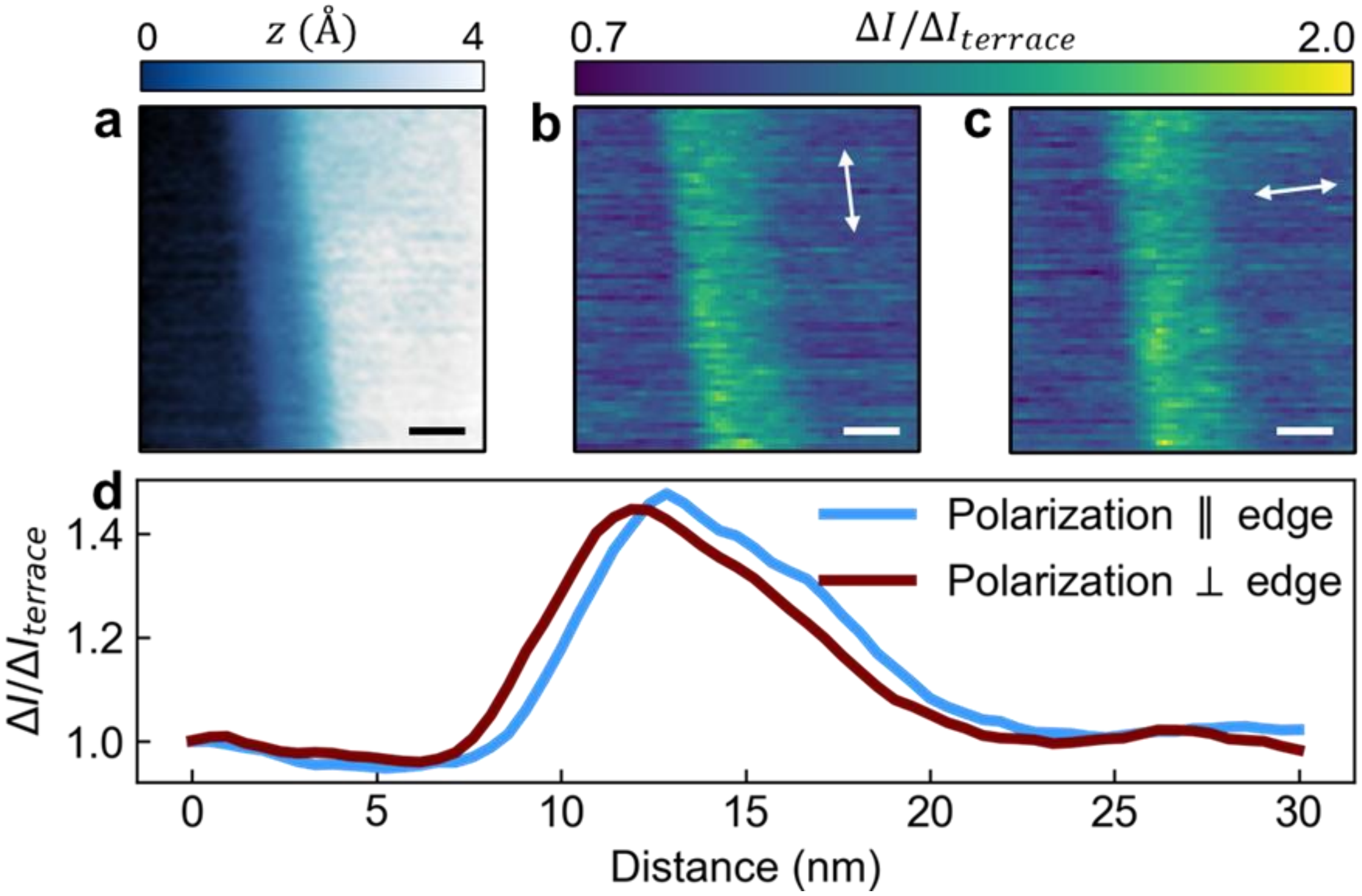

**Supplementary Fig. 7 | Comparison of the edge enhancement in $\Delta I$ from different in-plane polarization directions with respect to the edge.**

**a,** Topographic image of a 0.3 nm odd edge at $V_{bias}$ = -75 mV and $I$ = 200 pA from the TCI sample S1 (x=0.3). **b-c**, The $\Delta I$ maps taken at this area, $t_d$ = 0.4 ps, $V_{bias}$ = -75 mV, and $I$ = 200 pA with different in-plane pump polarization directions along (b) and across (c) the edge. The polarization directions are marked by white arrows; each pump had a fluence of 0.17 $mJ/cm^2$. **d**, Vertically averaged, normalized $\Delta I$ maps ($\Delta I/\Delta I_{terrace}$) from (b-c) show that the edge enhancements between these two polarizations are nearly identical. All scale bars in this figure are 5 nm**.**

# Supplementary Fig. 8

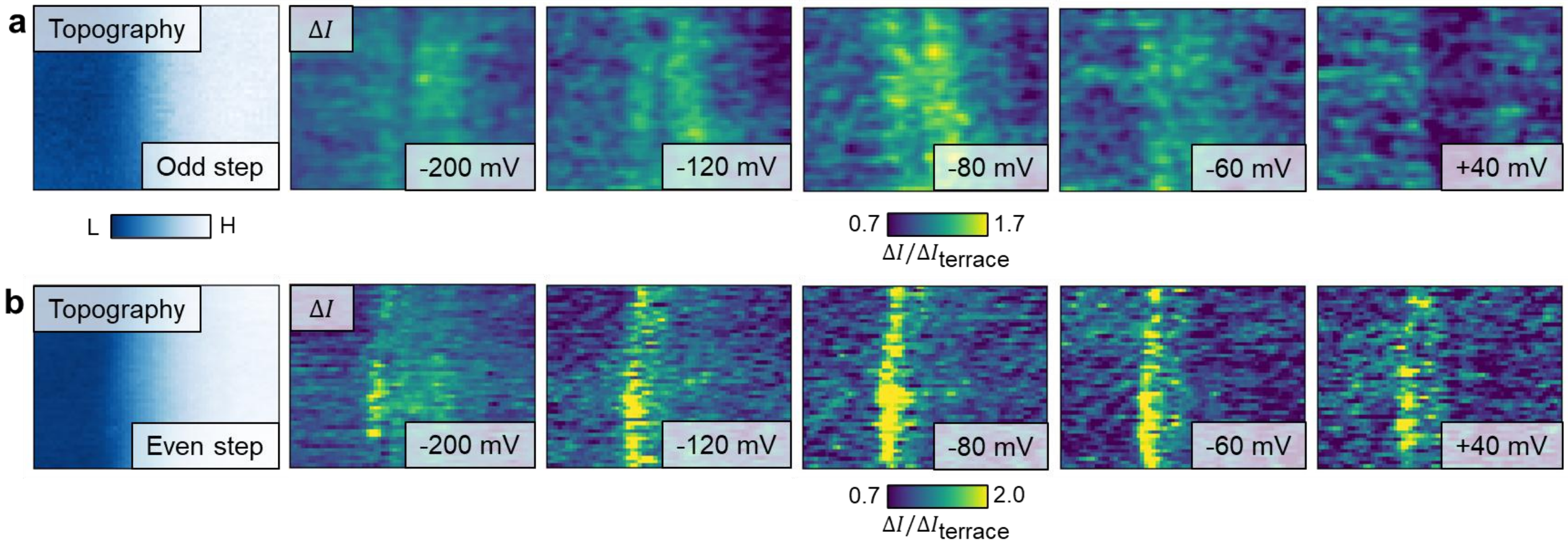

**Supplementary Fig. 8 | Detailed bias dependence of the $\Delta I$ maps from the odd and even steps of the TCI sample S3 (x=0.3).**

The topographic images and $\Delta I$ maps from the (a) odd step and (b) even step of the TCI sample S3 (same measurement conditions as Fig. 4 in the main text) at more detailed biases.

# Supplementary Fig. 9

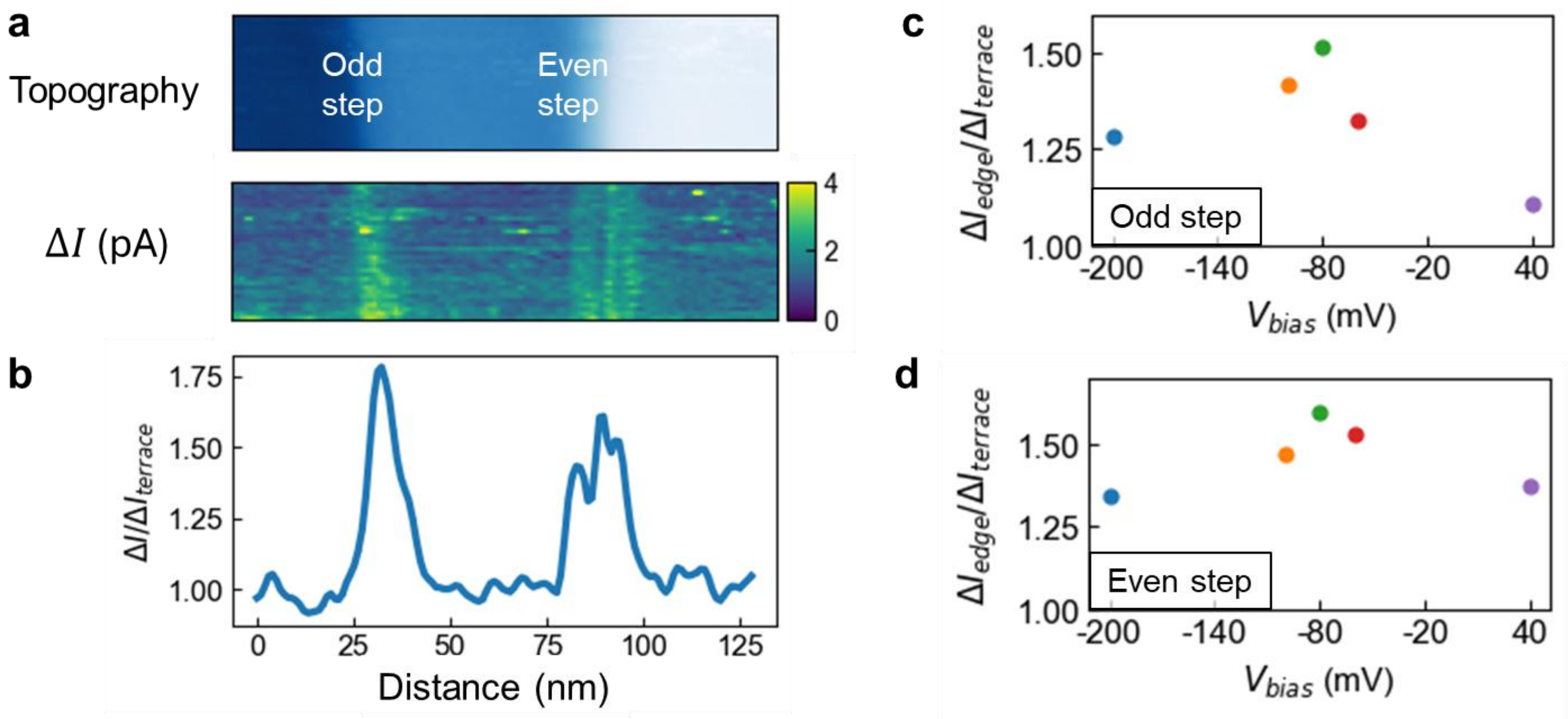

**Supplementary Fig. 9 | Comparison of the $\Delta I$ and its bias dependence between the even and odd step in the TCI phase.**

**a**, Topographic image and a $\Delta I$ map ($V_{\text{bias}}$ = -80 mV, $I$ = 200 pA, $t_{\text{d}}$ = 0.4 ps, FL = 0.16 $\text{mJ/cm}^2$, TCI sample S4) which encompasses an odd and even step edges in one scan. **b**, Horizontal distance plot (vertically averaged) of the $\Delta I$ map from (a) normalized by the terrace level. The even step edge also shows edge enhancement to some extent as it is also predicted to possess edge states (existing in bulk gap but dispersive, not confined at Dirac point) **c-d**, Bias dependence of the edge enhancement ($t_{\text{d}}$ = 0.4 ps, FL = 0.15 $\text{mJ/cm}^2$, TCI sample S3) from an (c) odd and (d) even step edges. Both show larger enhancements within the bulk gap where edge modes reside and provide extra local density of states compared to the terrace.